\documentclass[conference]{IEEEtran}
\IEEEoverridecommandlockouts
\usepackage{cite}
\usepackage{amsmath,amssymb,amsfonts}
\usepackage{algorithmic}
\usepackage{graphicx}
\usepackage{textcomp}
\usepackage{xcolor}
\usepackage[a4paper, total={184mm,239mm}]{geometry}
\def\BibTeX{{\rm B\kern-.05em{\sc i\kern-.025em b}\kern-.08em
    T\kern-.1667em\lower.7ex\hbox{E}\kern-.125emX}}

\usepackage{url}       
\usepackage{booktabs}
\usepackage{tikz}
\usetikzlibrary{positioning, fit, backgrounds, arrows.meta, calc, decorations.pathreplacing}
\usepackage{subcaption}
\usepackage{pgfplots}
\pgfplotsset{compat=1.18}
\usepackage{cleveref}

\crefname{figure}{Fig.}{Figs.}
\Crefname{figure}{Fig.}{Figs.}
\crefname{table}{Table}{Tables}
\Crefname{table}{Table}{Tables}
\crefname{section}{Section}{Sections}
\Crefname{section}{Section}{Sections}

\newif\ifblind
\blindfalse

\newif\ifarxiv
\arxivtrue

\begin{document}

\ifarxiv
\AddToHookNext{shipout/foreground}{\put(0.5\paperwidth,-14mm){\makebox[0pt]{\parbox[t]{\textwidth}{\centering\normalsize\color{red}This paper will appear in the proceedings of the Design, Automation and Test in Europe Conference (DATE 2027), Dresden, Germany, March 22--24, 2027.}}}}
\fi

\title{WaferSim: Exploiting Wafer-Scale Spatial\\
Architectures for Massively Parallel RTL Simulation\ifblind\else\thanks{The authors thank NSERC and Cerebras for funding support and helpful discussions.}\fi}

\ifblind
\author{\IEEEauthorblockN{Anonymous Author(s)}
\IEEEauthorblockA{\textit{Affiliations omitted for blind review}}
}
\else
\author{\IEEEauthorblockN{Soheil Gholami Shahrouz\textsuperscript{1}, Yulang Luo\textsuperscript{1}, and Vaughn Betz\textsuperscript{1,2}}
\IEEEauthorblockA{\textsuperscript{1}\textit{University of Toronto}, Toronto, Canada \quad \textsuperscript{2}\textit{Cerebras Systems}, Sunnyvale, USA\\
\{s.shahrouz, yulang.luo\}@mail.utoronto.ca, vaughn@eecg.utoronto.ca}
}
\fi

\maketitle

\begin{abstract}
Cycle-accurate RTL simulation is indispensable for hardware development, yet growing design complexity drives simulation runtimes ever higher, forcing verification engineers to either tolerate long turnaround times or cut back coverage. Stagnant single-core performance leaves single-threaded simulators unable to keep pace, and multicore CPUs struggle to exploit the abundant \emph{fine-grained} parallelism inherent in RTL simulation.

We present \emph{WaferSim}, which targets this fine-grained parallelism by mapping RTL simulation onto the second generation Cerebras Wafer-Scale Engine (WSE-2), a spatial architecture with hundreds of thousands of simple cores laid out in a grid and connected by an on-wafer communication fabric. WaferSim partitions the circuit at sequential element boundaries (registers and memory blocks) and assigns each state holder to a single processing element (PE) that computes its next value: the PE receives the state values it depends on, evaluates the intervening combinational logic, and multicasts the updated value over the on-wafer mesh NoC to every PE that consumes it. Compiling this mapping requires \emph{placement} of these PEs across the wafer and \emph{routing} of their data dependencies over the communication fabric via multicast, in a flow that mixes concepts from software execution (within a PE) and FPGA emulation (PE placement and routing between them). WaferSim is thus a hybrid of conventional parallel RTL simulation and FPGA-based logic emulation: it gains emulation's spatial parallelism without the long compile times of multi-FPGA CAD flows. We formulate the mapping problem so that VPR, an open source FPGA placement and routing flow, can be reused with minimal changes, without requiring a bespoke spatial compiler. WaferSim achieves up to 18.5$\times$ speedup over Verilator, a widely used CPU-based RTL simulator, demonstrating the promise of wafer-scale spatial architectures for accelerating RTL verification.
\end{abstract}


\section{Introduction}

Cycle-accurate RTL simulation is central to hardware development. Serving both design and verification, it runs constantly for design space exploration, debugging, and regression testing. Its cost is now a dominant share of the design effort: the 2024 Wilson Research Group study reports that design engineers spend, on average, 49\% of their time on verification, roughly on par with the 51\% spent on design itself~\cite{foster2024wilson}. Even so, only 14\% of IC/ASIC projects now achieve first silicon success, the lowest figure in two decades~\cite{foster2024wilson}, a sign that verification is not keeping up with design complexity.

This simulation bottleneck is only worsening. Single-thread performance has largely stagnated with the end of Dennard scaling, even as design complexity keeps rising~\cite{hennessy2019new,esmaeilzadeh2011dark}. A single-threaded simulator thus falls further behind every process generation, and waiting for faster cores is no longer an option. The most direct way to accelerate simulation, and thereby speed up hardware development, is to exploit parallelism.

Fortunately, RTL simulation is abundantly parallel. As \Cref{fig:dag} illustrates, each register's next state computation is an independent partition of the circuit's dataflow graph, so many partitions can be evaluated concurrently. But this parallelism is \emph{fine-grained}: each partition performs only a little computation but must exchange register values with others. Conventional hardware struggles to convert this structure into speedup. Multicore CPUs are throttled by synchronization and cache coherence traffic once partitions are spread across threads~\cite{snyder2018verilator,wang2023repcut}, and GPUs fit the irregular, communication heavy workload poorly~\cite{guo2025gem,zhang2024gl0am}. This structure instead calls for many simple cores with cheap, direct communication~\cite{emami2025parendi}.

Two approaches move in this direction. FPGA-based emulation maps the design spatially onto reconfigurable fabric and delivers excellent parallelism and throughput~\cite{karandikar2018firesim,whangbo2024fireaxe}, but its compile flow (logic synthesis, placement and routing, and multi-FPGA partitioning) can take hours, which is prohibitive for fast design space exploration iterations~\cite{hung2018challenges,elsabbagh2023accelerating}. Manycore accelerators instead push toward more, simpler cores, scaling from a few hundred to a few thousand across custom manycores~\cite{emami2023manticore,feng2026ramp} and Graphcore IPUs~\cite{emami2025parendi,jia2019dissecting}. These scale well beyond a CPU, but a few thousand cores is still modest next to the fine-grained parallelism a large design exposes. These systems reveal a clear trend: simulation speed keeps rising with core count, so the natural target is a spatial architecture with simple cores joined by a cheap communication network.

We take that conclusion to its limit. \emph{WaferSim} maps cycle-accurate RTL simulation onto the second generation Cerebras Wafer-Scale Engine (WSE-2), a spatial architecture with 850{,}000 simple cores arranged in a 2D mesh and joined by a statically routed on-wafer fabric~\cite{lie2023cerebras}, two orders of magnitude more cores than an IPU. WaferSim partitions the circuit at sequential element boundaries, assigns each register or memory block to a single processing element (PE) that evaluates its combinational cone, and multicasts each updated value over the fabric to the PEs that consume it. Because the fabric is a fixed grid with statically configured routes and a limited number of virtual channels, mapping a design onto it is inherently a \emph{placement-and-routing} problem.

A key observation is that this wafer mapping problem closely resembles the one FPGA CAD already solves, so we frame it as FPGA placement and routing and reuse VPR~\cite{elgammal2025vtr} rather than building a bespoke spatial compiler. WaferSim is thereby a hybrid: it compiles like a software compiler \emph{within} a PE and like an FPGA CAD flow \emph{between} PEs. This reuse does not inherit FPGA compile times, because the granularity differs: FPGA emulation places and routes LUT- and FF-level primitives, whereas WaferSim's \emph{abstract} netlist has one primitive per multibit register (or memory block) with its combinational cone, and one net per register value, a far smaller problem.

This paper makes the following contributions:
\begin{itemize}
  \item \emph{WaferSim}, a system that maps cycle-accurate RTL simulation onto the Cerebras WSE-2, showing that wafer-scale spatial architectures are a natural target for the fine-grained parallelism of RTL simulation.
  \item A formulation of wafer mapping as an FPGA placement and routing problem over an abstract, register granularity netlist, compiling far faster than an FPGA CAD flow.
  \item An evaluation of WaferSim against Verilator, a widely used CPU-based RTL simulator, demonstrating up to 18.5$\times$ speedup and showing the promise of wafer-scale spatial hardware for accelerating RTL verification.
\end{itemize}

\section{Preliminaries}
\label{sec:background}

\subsection{The Cerebras Wafer-Scale Engine}
\label{sec:background-wse}

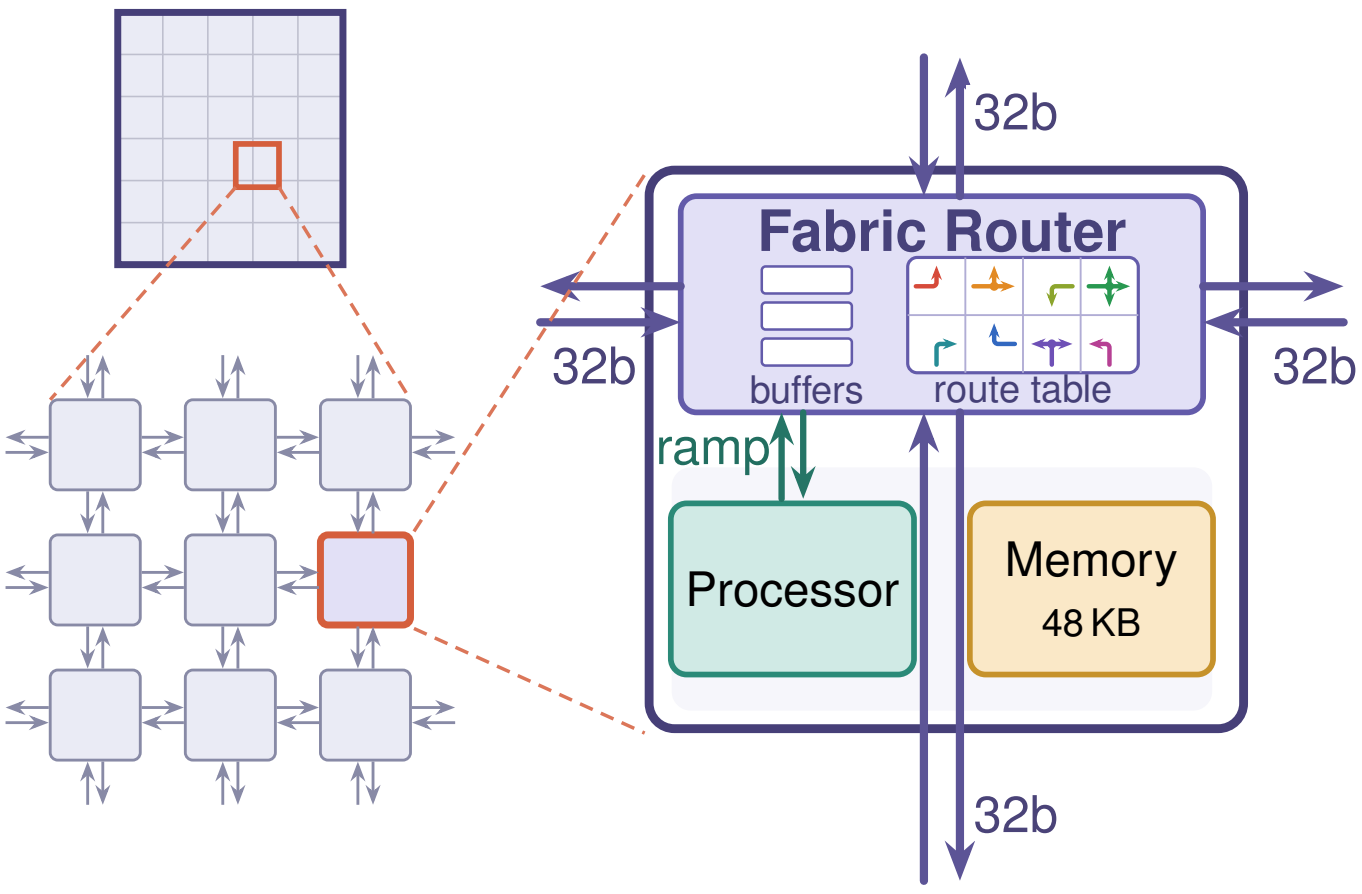
\begin{figure}[t]
  \centering
  \definecolor{perouterfill}{RGB}{226,224,246}
  \definecolor{perouterline}{RGB}{99,91,170}
  \definecolor{peprocfill}{RGB}{208,234,229}
  \definecolor{peprocline}{RGB}{43,138,120}
  \definecolor{pememfill}{RGB}{250,232,199}
  \definecolor{pememline}{RGB}{198,146,43}
  \definecolor{pemeshfill}{RGB}{234,235,245}
  \definecolor{pemeshline}{RGB}{136,138,166}
  \definecolor{peboxline}{RGB}{70,63,120}
  \definecolor{pelink}{RGB}{92,84,150}
  \definecolor{peregion}{RGB}{246,246,251}
  \definecolor{peaccent}{RGB}{213,94,60}
  \definecolor{rtA}{RGB}{214,74,58}
  \definecolor{rtB}{RGB}{226,138,36}
  \definecolor{rtC}{RGB}{140,165,45}
  \definecolor{rtD}{RGB}{40,152,80}
  \definecolor{rtE}{RGB}{38,140,150}
  \definecolor{rtF}{RGB}{50,104,192}
  \definecolor{rtG}{RGB}{110,80,182}
  \definecolor{rtH}{RGB}{182,64,148}

  \resizebox{\columnwidth}{!}{%
  \begin{tikzpicture}[
    font=\fontsize{8}{9.6}\selectfont\sffamily,
    >=Stealth,
    tile/.style={
      rounded corners=1.2pt, draw=pemeshline, fill=pemeshfill,
      line width=0.45pt, minimum size=0.5cm, inner sep=0},
    tilehi/.style={tile, draw=peaccent, fill=perouterfill, line width=1.1pt},
    meshlink/.style={-{Stealth[length=1.1mm]}, line width=0.45pt, pemeshline},
    hlaneA/.style={meshlink, transform canvas={yshift=0.42mm}},
    hlaneB/.style={meshlink, transform canvas={yshift=-0.42mm}},
    vlaneA/.style={meshlink, transform canvas={xshift=0.42mm}},
    vlaneB/.style={meshlink, transform canvas={xshift=-0.42mm}},
    router/.style={
      rounded corners=2.5pt, draw=perouterline, fill=perouterfill,
      line width=0.9pt},
    proc/.style={
      rounded corners=2.5pt, draw=peprocline, fill=peprocfill,
      line width=0.9pt, align=center, inner sep=1.5pt,
      font=\fontsize{7.5}{8.5}\selectfont\sffamily},
    mem/.style={
      rounded corners=2.5pt, draw=pememline, fill=pememfill,
      line width=0.9pt, align=center, inner sep=1.5pt,
      font=\fontsize{7.5}{8.5}\selectfont\sffamily},
    flink/.style={
      -{Stealth[length=2.2mm]}, line width=1.3pt, pelink, line cap=round},
    ramp/.style={
      -{Stealth[length=1.8mm]}, line width=1.0pt, peprocline!85!black,
      line cap=round},
    zoom/.style={
      dashed, line width=0.55pt, peaccent!85,
      dash pattern=on 2.2pt off 1.4pt},
    lbl32/.style={
      font=\fontsize{8}{9.6}\selectfont\sffamily, text=pelink!80!black, inner sep=1.2pt,
      fill=white},
    icon/.style={draw=perouterline, line width=0.4pt},
  ]

    \def\wl{0.375}\def\wr{1.625}\def\wb{3.0}\def\wt{4.4}
    \fill[pemeshfill] (\wl,\wb) rectangle (\wr,\wt);
    \foreach \k in {1,...,4} {
      \pgfmathsetmacro\gx{\wl+\k*(\wr-\wl)/5}
      \draw[pemeshline!55, line width=0.25pt] (\gx,\wb) -- (\gx,\wt);
    }
    \foreach \k in {1,...,5} {
      \pgfmathsetmacro\gy{\wb+\k*(\wt-\wb)/6}
      \draw[pemeshline!55, line width=0.25pt] (\wl,\gy) -- (\wr,\gy);
    }
    \draw[peboxline, line width=1.1pt] (\wl,\wb) rectangle (\wr,\wt);
    \def\hx{1.15}\def\hy{3.55}
    \draw[peaccent, line width=0.9pt] (\hx-0.12,\hy-0.12) rectangle (\hx+0.12,\hy+0.12);

    \draw[zoom] (\hx-0.12,\hy-0.12) -- (0.0,2.25);
    \draw[zoom] (\hx+0.12,\hy-0.12) -- (2.0,2.25);

    \foreach \i in {0,1,2} {
      \foreach \j in {0,1,2} {
        \node[tile] (m\i\j) at (0.25+\i*0.75, 0.5+\j*0.75) {};
      }
    }
    \node[tilehi] (mhi) at (1.75,1.25) {};

    \foreach \j in {0,1,2} \foreach \a/\b in {0/1,1/2} {
      \draw[hlaneA] (m\a\j.east) -- (m\b\j.west);
      \draw[hlaneB] (m\b\j.west) -- (m\a\j.east);
    }
    \foreach \i in {0,1,2} \foreach \a/\b in {0/1,1/2} {
      \draw[vlaneA] (m\i\a.north) -- (m\i\b.south);
      \draw[vlaneB] (m\i\b.south) -- (m\i\a.north);
    }
    \foreach \j in {0,1,2} {
      \draw[hlaneA] (m0\j.west) -- ([xshift=-0.24cm]m0\j.west);
      \draw[hlaneB] ([xshift=-0.24cm]m0\j.west) -- (m0\j.west);
    }
    \foreach \i in {0,1,2} {
      \draw[vlaneA] (m\i2.north) -- ([yshift=0.24cm]m\i2.north);
      \draw[vlaneB] ([yshift=0.24cm]m\i2.north) -- (m\i2.north);
      \draw[vlaneA] (m\i0.south) -- ([yshift=-0.24cm]m\i0.south);
      \draw[vlaneB] ([yshift=-0.24cm]m\i0.south) -- (m\i0.south);
    }
    \foreach \r in {0,2} {
      \draw[hlaneA] (m2\r.east) -- ([xshift=0.24cm]m2\r.east);
      \draw[hlaneB] ([xshift=0.24cm]m2\r.east) -- (m2\r.east);
    }

    \begin{scope}[xshift=-1cm]
    \node[rounded corners=4pt, draw=peboxline, line width=1.4pt, fill=white,
          minimum width=3.3cm, minimum height=3.1cm, anchor=south west,
          inner sep=0] (pebox) at (4.3,0.4) {};

    \node[rounded corners=3pt, fill=peregion, draw=none,
          minimum width=3.0cm, minimum height=1.35cm, anchor=center,
          inner sep=0] at (5.95,1.2) {};

    \node[router, minimum width=2.9cm, minimum height=1.2cm, anchor=center]
      (rtr) at (5.95,2.78) {};
    \node[font=\fontsize{9}{10.8}\selectfont\sffamily\bfseries,
          text=perouterline!72!black]
      at (5.95,3.19) {Fabric Router};
    \node[rounded corners=1.5pt, draw=perouterline, line width=0.5pt,
          fill=white, minimum width=1.28cm, minimum height=0.64cm, inner sep=0]
      at (6.40,2.72) {};
    \foreach \gx in {6.08,6.40,6.72}
      \draw[perouterline!50, line width=0.3pt] (\gx,2.40) -- (\gx,3.04);
    \draw[perouterline!50, line width=0.3pt] (5.76,2.72) -- (7.04,2.72);
    \begin{scope}[
      route/.style={-{Stealth[length=0.8mm]}, line width=0.7pt,
        rounded corners=0.6pt, line cap=round}]
      \draw[route, rtA] (5.805,2.88) -- (5.92,2.88) -- (5.92,2.995);
      \draw[route, rtB] (6.125,2.88) -- (6.24,2.88) -- (6.24,2.995);   
      \draw[route, rtB] (6.24,2.88) -- (6.355,2.88);
      \fill[rtB] (6.24,2.88) circle (0.025);
      \draw[route, rtC] (6.675,2.88) -- (6.56,2.88) -- (6.56,2.765);
      \draw[route, rtD] (6.765,2.88) -- (6.88,2.88) -- (6.88,2.995);   
      \draw[route, rtD] (6.88,2.88) -- (6.995,2.88);
      \draw[route, rtD] (6.88,2.88) -- (6.88,2.765);
      \fill[rtD] (6.88,2.88) circle (0.025);
      \draw[route, rtE] (5.92,2.445) -- (5.92,2.56) -- (6.035,2.56);
      \draw[route, rtF] (6.355,2.56) -- (6.24,2.56) -- (6.24,2.675);
      \draw[route, rtG] (6.56,2.445) -- (6.56,2.56) -- (6.445,2.56);   
      \draw[route, rtG] (6.56,2.56) -- (6.675,2.56);
      \fill[rtG] (6.56,2.56) circle (0.025);
      \draw[route, rtH] (6.88,2.445) -- (6.88,2.56) -- (6.765,2.56);
    \end{scope}
    \node[font=\fontsize{6}{7.2}\selectfont\sffamily, text=perouterline!70!black]
      at (6.40,2.31) {route table};
    \foreach \k in {0,1,2}
      \draw[icon, fill=white, rounded corners=0.6pt]
        (4.95,2.44+\k*0.20) rectangle ++(0.5,0.15);
    \node[font=\fontsize{6}{7.2}\selectfont\sffamily, text=perouterline!70!black]
      at (5.20,2.31) {buffers};

    \node[proc, minimum width=1.35cm, minimum height=0.95cm, anchor=center]
      (proc) at (5.12,1.2) {Processor};
    \node[mem, minimum width=1.35cm, minimum height=0.95cm, anchor=center]
      (mem) at (6.78,1.2) {Memory\\[1pt]{\fontsize{6}{7.2}\selectfont 48\,KB}};

    \draw[ramp, transform canvas={xshift=0.6mm}]  (5.12,2.18) -- (5.12,1.7);
    \draw[ramp, transform canvas={xshift=-0.6mm}] (5.12,1.7)  -- (5.12,2.18);
    \node[font=\fontsize{8}{9.6}\selectfont\sffamily, text=peprocline!80!black]
      at (4.68,1.94) {ramp};

    \draw[flink, transform canvas={xshift=1.0mm}]  (5.95,3.38) -- (5.95,4.15);
    \draw[flink, transform canvas={xshift=-1.0mm}] (5.95,4.15) -- (5.95,3.38);
    \node[lbl32] at (6.36,3.85) {32b};
    \draw[flink, transform canvas={yshift=1.0mm}]  (4.5,2.78) -- (3.72,2.78);
    \draw[flink, transform canvas={yshift=-1.0mm}] (3.72,2.78) -- (4.5,2.78);
    \node[lbl32] at (4.02,2.44) {32b};
    \draw[flink, transform canvas={yshift=1.0mm}]  (7.4,2.78) -- (8.18,2.78);
    \draw[flink, transform canvas={yshift=-1.0mm}] (8.18,2.78) -- (7.4,2.78);
    \node[lbl32] at (8.02,2.44) {32b};
    \draw[flink, transform canvas={xshift=1.0mm}]  (5.95,2.18) -- (5.95,-0.42);
    \draw[flink, transform canvas={xshift=-1.0mm}] (5.95,-0.42) -- (5.95,2.18);
    \node[lbl32] at (6.36,-0.05) {32b};
    \end{scope}

    \draw[zoom] (mhi.north east) -- (3.3,3.5);
    \draw[zoom] (mhi.south east) -- (3.3,0.4);

  \end{tikzpicture}%
  }
  \caption{From wafer to PE: the WSE-2's mesh of 850{,}000 PEs, and each PE's
    processor, local memory, and fabric router. The router's route table steers
    each incoming wavelet, based on its color, onto one or more outgoing links.}
  \label{fig:wse-pe}
\end{figure}

The second generation Cerebras Wafer-Scale Engine (WSE-2) is a wafer-scale chip that integrates 850{,}000 PEs in a two-dimensional mesh, connected by an on-wafer communication fabric~\cite{lie2023cerebras,lauterbach2021path}. WSE-2 uses a distributed memory model: each PE owns private local SRAM (48~KB), and PEs exchange data only by sending packets on the fabric rather than through a shared address space~\cite{lie2023cerebras,luczynski2024near}. Programs are therefore expressed as fine-grained dataflow over statically configured routes, implemented by a fabric router at each PE, as shown in \Cref{fig:wse-pe}.

Each router exposes five bidirectional links, four in the cardinal directions to neighboring routers and one \emph{ramp} link to the local processor, each carrying 32 bits per cycle per direction. Data moves as fixed size 32-bit packets called \emph{wavelets}; a wavelet traverses one link in one clock cycle~\cite{luczynski2024near,selig2022cerebras}. Routing is entirely static: every router holds a \emph{route table}, and each wavelet has a \emph{color} that indexes it. Multiple colors share each physical link through time multiplexing, analogous to virtual channels in networks-on-chip~\cite{enright2022chip}. WSE-2 supports 24 colors, a hard limit on concurrent routes passing through a single PE. Routers can natively \emph{multicast} by duplicating an incoming wavelet to the local processor ramp and to one or more fabric egress links simultaneously.

Each PE's processor is a fully general purpose core clocked at 1.1~GHz, with an instruction set spanning arithmetic, logical, comparison, load/store, and branch operations~\cite{lie2023cerebras}. This programmability lets a single PE evaluate the arbitrary combinational logic of an RTL partition. At each processor, execution is organized around fabric data movement through \emph{wavelet-triggered tasks}, which fire when a single wavelet arrives and invoke a handler~\cite{lie2023cerebras,selig2022cerebras}.

WSE-2 is programmed in CSL, a domain specific language that exposes hardware structures such as colors and tasks directly~\cite{selig2022cerebras}. A CSL program consists of a kernel for each PE and a top level \emph{layout} that assigns kernels to grid locations and statically configures each router's colors and routes, so both computation and communication are fixed at compile time. A host program loads the compiled executable onto the device, streams input data in, and reads results back. This is the target that WaferSim's backend emits.

\subsection{Parallel RTL Simulation}
\label{sec:background-rtlsim}

\providecommand{\clk}[1]{%
  \draw[line width=0.5pt]
    ($(#1.south west)+(0,2.4mm)$) --
    ($(#1.south west)+(1.7mm,1.2mm)$) --
    ($(#1.south west)+(0,0mm)$);%
}

\definecolor{dagread}{RGB}{0, 105, 105}
\definecolor{dagwrite}{RGB}{180, 90, 0}

\begin{figure}[t]
  \centering
  \begin{subfigure}[b]{0.49\columnwidth}
    \centering
    \resizebox{\linewidth}{!}{%
    \begin{tikzpicture}[
      font=\scriptsize\sffamily,
      >=Stealth,
      reg/.style={
        draw, minimum size=6mm, inner sep=1pt, line width=0.6pt,
        font=\sffamily\bfseries},
      comb/.style={
        draw, circle, minimum size=5mm, inner sep=0pt,
        fill=gray!8, line width=0.5pt},
      arr/.style={->, line width=0.5pt},
    ]

      \node[reg] (R1) at (0.0,  0.4) {R1};
      \node[reg] (R0) at (4.9,  1.15) {R0};
      \node[reg] (R2) at (4.9, -0.3) {R2};
      \clk{R0}\clk{R1}\clk{R2}

      \node[comb] (n1) at (1.3,  1.9) {1};
      \node[comb] (n2) at (1.3,  0.4) {2};
      \node[comb] (n3) at (1.3, -1.0) {3};
      \node[comb] (n4) at (2.5,  1.9) {4};
      \node[comb] (n5) at (2.5,  0.4) {5};
      \node[comb] (n6) at (2.5, -1.0) {6};
      \node[comb] (n7) at (3.7,  1.15) {7};
      \node[comb] (n8) at (3.7, -0.3) {8};

      \draw[arr] (R1) -- (n2);
      \draw[arr] (R0.north) -- (4.9,2.6) -- (1.3,2.6) -- (n1.north);
      \draw[arr] (R2.south) -- (4.9,-2.2) -- (1.3,-2.2) -- (n3.south);

      \draw[arr] (n1) -- (n4);
      \draw[arr] (n1) -- (n5);
      \draw[arr] (n2) -- (n5);
      \draw[arr] (n2) -- (n6);
      \draw[arr] (n3) -- (n6);
      \draw[arr] (n4) -- (n7);
      \draw[arr] (n5) -- (n7);
      \draw[arr] (n5) -- (n8);
      \draw[arr] (n6) -- (n8);

      \draw[arr] (n7.east) -- (R0.west);
      \draw[arr] (n8.east) -- (R2.west);
      \draw[arr] (n6.south) -- (2.5,-1.7) -- (-0.5,-1.7) -- (-0.5,0.4) -- (R1.west);

    \end{tikzpicture}%
    }
    \caption{RTL netlist.}
    \label{fig:netlist}
  \end{subfigure}
  \hfill
  \begin{subfigure}[b]{0.49\columnwidth}
    \centering
    \resizebox{\linewidth}{!}{%
    \begin{tikzpicture}[
      font=\scriptsize\sffamily,
      >=Stealth,
      op/.style={
        draw, circle, minimum size=5mm, inner sep=0pt,
        fill=gray!8, line width=0.5pt},
      rd/.style={font=\scriptsize\sffamily\bfseries, color=dagread, inner sep=1pt},
      wr/.style={font=\scriptsize\sffamily\bfseries, color=dagwrite, inner sep=1pt},
      arr/.style={->, line width=0.5pt},
    ]

      \node[rd] (R0m) at (0.6, 3.0) {R0$_{\text{curr}}$};
      \node[rd] (R1m) at (2.0, 3.0) {R1$_{\text{curr}}$};
      \node[rd] (R2m) at (3.4, 3.0) {R2$_{\text{curr}}$};

      \node[op] (n1) at (0.6, 2.2) {1};
      \node[op] (n2) at (2.0, 2.2) {2};
      \node[op] (n3) at (3.4, 2.2) {3};
      \node[op] (n4) at (0.3, 1.4) {4};
      \node[op] (n5) at (1.6, 1.4) {5};
      \node[op] (n6) at (3.0, 1.4) {6};
      \node[op] (n7) at (0.9, 0.6) {7};
      \node[op] (n8) at (2.3, 0.6) {8};

      \node[wr] (R0p) at (0.9, -0.3) {R0$_{\text{next}}$};
      \node[wr] (R2p) at (2.3, -0.3) {R2$_{\text{next}}$};
      \node[wr] (R1p) at (3.8, -0.3) {R1$_{\text{next}}$};

      \begin{scope}[on background layer]
        \tikzset{blob/.style={line width=7mm, line join=round, line cap=round}}
        \begin{scope}[transparency group, opacity=0.30]
          \draw[blob, blue, fill=blue]
            (n1.center) -- (n2.center) -- (n5.center) -- (n7.center) -- (n4.center) -- cycle;
        \end{scope}
        \begin{scope}[transparency group, opacity=0.30]
          \draw[blob, line width=10mm, green!55!black, fill=green!55!black]
            (n1.center) -- (n2.center) -- (n3.center) -- (n6.center) -- (n8.center) -- (n5.center) -- cycle;
        \end{scope}
        \begin{scope}[transparency group, opacity=0.30]
          \draw[blob, red, fill=red]
            (n2.center) -- (n3.center) -- (n6.center) -- cycle;
        \end{scope}
      \end{scope}

      \draw[arr] (R0m) -- (n1);
      \draw[arr] (R1m) -- (n2);
      \draw[arr] (R2m) -- (n3);
      \draw[arr] (n1) -- (n4);
      \draw[arr] (n1) -- (n5);
      \draw[arr] (n2) -- (n5);
      \draw[arr] (n2) -- (n6);
      \draw[arr] (n3) -- (n6);
      \draw[arr] (n4) -- (n7);
      \draw[arr] (n5) -- (n7);
      \draw[arr] (n5) -- (n8);
      \draw[arr] (n6) -- (n8);
      \draw[arr] (n7) -- (R0p);
      \draw[arr] (n8) -- (R2p);
      \draw[arr] (n6) -- (R1p);

    \end{tikzpicture}%
    }
    \caption{Directed acyclic graph (DAG).}
    \label{fig:dag}
  \end{subfigure}

  \par\medskip
  \begin{subfigure}[b]{0.63\columnwidth}
    \centering
    \resizebox{\linewidth}{!}{%
    \begin{tikzpicture}[
      font=\small\sffamily,
      >=Stealth,
      pe/.style={
        rounded corners=3pt, minimum width=3.2cm, minimum height=7.5mm,
        inner sep=3pt, align=center},
      r0/.style={pe, fill=blue!22},
      r1/.style={pe, fill=red!25},
      r2/.style={pe, fill=green!55!black!30},
      snode/.style={
        circle, draw, fill=gray!12, line width=0.4pt,
        minimum size=4.5mm, inner sep=0pt, font=\scriptsize},
      snd/.style={->, line width=0.8pt},
      hdr/.style={font=\small\sffamily\bfseries},
    ]

      \def\ya{1.8}   
      \def\yb{0.9}   
      \def\yc{0.0}   
      \def\cbx{4.6}  

      \node[r0, anchor=west] (a0) at (0,\ya) {};
      \node[r1, anchor=west] (a1) at (0,\yb) {};
      \node[r2, anchor=west] (a2) at (0,\yc) {};
      \node[r0, anchor=west] (b0) at (\cbx,\ya) {};
      \node[r1, anchor=west] (b1) at (\cbx,\yb) {};
      \node[r2, anchor=west] (b2) at (\cbx,\yc) {};

      \foreach [count=\i from 0] \n in {1,2,4,5,7} {
        \node[snode] at ($(a0.west)+(0.35+\i*0.55,0)$) {\n};
        \node[snode] at ($(b0.west)+(0.35+\i*0.55,0)$) {\n};
      }
      \foreach [count=\i from 0] \n in {2,3,6} {
        \node[snode] at ($(a1.west)+(0.9+\i*0.55,0)$) {\n};
        \node[snode] at ($(b1.west)+(0.9+\i*0.55,0)$) {\n};
      }
      \foreach [count=\i from 0] \n in {1,2,3,5,6,8} {
        \node[snode] at ($(a2.west)+(0.3+\i*0.5,0)$) {\n};
        \node[snode] at ($(b2.west)+(0.3+\i*0.5,0)$) {\n};
      }

      \coordinate (cbl) at ($(a0.east)+(0.18,0)$);
      \coordinate (cbr) at ($(b0.west)-(0.18,0)$);
      \coordinate (btop) at ($(a0.north)+(0,0.16)$);
      \coordinate (bbot) at ($(a2.south)+(0,-0.16)$);
      \draw[line width=1.6pt, gray!70, line cap=round] (cbl|-btop) -- (cbl|-bbot);
      \draw[line width=1.6pt, gray!70, line cap=round] (cbr|-btop) -- (cbr|-bbot);
      \node[font=\tiny, gray!55!black, anchor=south, inner sep=1pt] at (cbl|-btop) {barrier};
      \node[font=\tiny, gray!55!black, anchor=south, inner sep=1pt] at (cbr|-btop) {barrier};

      \draw[snd, blue]
        (a0.east) to[out=0,in=180]
        node[midway, above, font=\scriptsize, blue] {$R_0$} ($(b0.west)+(0,0.12)$);
      \draw[snd, blue] (a0.east) to[out=0,in=180] ($(b2.west)+(0,0.16)$);
      \draw[snd, red] (a1.east) to[out=0,in=180] ($(b0.west)+(0,-0.12)$);
      \draw[snd, red] (a1.east) to[out=0,in=180]
        node[pos=0.55, above, font=\scriptsize, red] {$R_1$} ($(b1.west)+(0,0.12)$);
      \draw[snd, red] (a1.east) to[out=0,in=180] ($(b2.west)+(0,0.0)$);
      \draw[snd, green!55!black] (a2.east) to[out=0,in=180] ($(b1.west)+(0,-0.12)$);
      \draw[snd, green!55!black] (a2.east) to[out=0,in=180]
        node[pos=0.55, below, font=\scriptsize, green!55!black] {$R_2$} ($(b2.west)+(0,-0.16)$);

      \node[hdr] at (a0.north) [yshift=6mm] {Compute};
      \node[hdr] at ($(a0.north)!0.5!(b0.north)$) [yshift=6mm] {Comm.};
      \node[hdr] at (b0.north) [yshift=6mm] {Compute};

      \coordinate (yb) at ($(a2.south)+(0,-0.4)$);
      \draw[decorate, decoration={brace, amplitude=5pt, mirror}]
        (a0.west |- yb) -- (cbl |- yb)
        node[midway, below=6pt] {Cycle $k$};
      \draw[decorate, decoration={brace, amplitude=5pt, mirror}]
        (cbl |- yb) -- (b2.south east |- yb)
        node[midway, below=6pt] {Cycle $k{+}1$};

    \end{tikzpicture}%
    }
    \caption{Per-cycle execution schedule.}
    \label{fig:schedule}
  \end{subfigure}
  \hfill
  \begin{subfigure}[b]{0.34\columnwidth}
    \centering
    \resizebox{\linewidth}{!}{%
    \begin{tikzpicture}[
      font=\scriptsize\sffamily,
      >=Stealth,
      proc/.style={
        rounded corners=1pt, draw, minimum size=4.8mm, inner sep=0.5pt,
        line width=0.5pt, font=\scriptsize\bfseries},
      empty/.style={proc, fill=gray!6, draw=gray!50, text=gray!55,
        font=\tiny},
      rtr/.style={
        draw, circle, minimum size=3.2mm, inner sep=0pt,
        fill=gray!18, line width=0.4pt},
      link/.style={
        -{Stealth[length=1.1mm]}, line width=0.28pt, gray!45},
      ramp/.style={
        -{Stealth[length=0.8mm]}, line width=0.15pt, black!45},
      selfloop/.style={
        -{Stealth[length=1.0mm]}, line width=0.5pt, line cap=round},
      route/.style={
        -{Stealth[length=1.6mm]}, line width=0.8pt, line cap=round},
      deliver/.style={
        -{Stealth[length=0.8mm]}, line width=0.15pt},
    ]
      \def\S{1.5}    
      \def\dx{0.56}  
      \def\dy{0.56}  

      \foreach \c in {0,1,2}{
        \foreach \r in {0,1,2}{
          \node[rtr] (R\c\r) at (\c*\S,\r*\S) {};
        }
      }

      \tikzset{lu/.style={link,transform canvas={yshift=0.45mm}},   
               ld/.style={link,transform canvas={yshift=-0.45mm}},  
               lr/.style={link,transform canvas={xshift=0.45mm}},   
               ll/.style={link,transform canvas={xshift=-0.45mm}}}  
      \draw[ld] (R12) -- (R02);                 
      \draw[lu] (R12) -- (R22);                 
      \draw[ld] (R22) -- (R12);                 
      \draw[lu] (R01) -- (R11);                 
      \draw[ld] (R21) -- (R11);                 
      \draw[lu] (R00) -- (R10);                 
      \draw[ld] (R10) -- (R00);                 
      \draw[lu] (R10) -- (R20);                 
      \draw[lr] (R00) -- (R01);                 
      \draw[ll] (R01) -- (R00);                 
      \draw[ll] (R02) -- (R01);                 
      \draw[ll] (R11) -- (R10);                 
      \draw[lr] (R11) -- (R12);                 
      \draw[lr] (R20) -- (R21);                 
      \draw[lr] (R21) -- (R22);                 
      \draw[ll] (R22) -- (R21);                 

      \foreach \c/\r in {1/2,2/2,0/1,2/1,0/0,1/0}{
        \node[empty] (P\c\r) at (\c*\S-\dx,\r*\S+\dy) {};
      }
      \node[proc, fill=blue!22]           (P02) at (0*\S-\dx,2*\S+\dy) {R0};
      \node[proc, fill=red!25]            (P11) at (1*\S-\dx,1*\S+\dy) {R1};
      \node[proc, fill=green!55!black!30] (P20) at (2*\S-\dx,0*\S+\dy) {R2};

      \foreach \c/\r in {1/2,2/2,0/1,2/1,0/0,1/0}{
        \draw[ramp] (P\c\r) to[bend left=14] (R\c\r);
        \draw[ramp] (R\c\r) to[bend left=14] (P\c\r);
      }

      \draw[selfloop, blue]
        ($(P02.north west)!0.4!(P02.north)$) .. controls +(115:3.4mm) and +(165:3.4mm) .. ($(P02.north west)!0.4!(P02.west)$);
      \draw[selfloop, red]
        ($(P11.north west)!0.4!(P11.north)$) .. controls +(115:3.4mm) and +(165:3.4mm) .. ($(P11.north west)!0.4!(P11.west)$);
      \draw[selfloop, green!55!black]
        ($(P20.north west)!0.4!(P20.north)$) .. controls +(115:3.4mm) and +(165:3.4mm) .. ($(P20.north west)!0.4!(P20.west)$);

      \draw[route, red, transform canvas={yshift=-0.35mm}] (R11) -- (R01);
      \draw[route, red, transform canvas={xshift=0.35mm}]  (R01) -- (R02);
      \draw[route, green!55!black, transform canvas={yshift=-0.35mm}] (R20) -- (R10);
      \draw[route, green!55!black, transform canvas={xshift=0.35mm}]  (R10) -- (R11);
      \draw[route, blue, transform canvas={yshift=0.35mm}]  (R02) -- (R12);
      \draw[route, blue, transform canvas={xshift=-0.35mm}] (R12) -- (R11);
      \draw[route, red,  transform canvas={yshift=0.22mm}]  (R11) -- (R21);
      \draw[route, blue, transform canvas={yshift=0.62mm}]  (R11) -- (R21);
      \draw[route, red,  transform canvas={xshift=-0.22mm}] (R21) -- (R20);
      \draw[route, blue, transform canvas={xshift=0.22mm}]  (R21) -- (R20);

      \draw[deliver, red]            (R02.135) -- (P02.south east);  
      \draw[deliver, green!55!black] (R11.135) -- (P11.south east);  
      \draw[deliver, red]            (R20.135) -- (P20.south east);  
      \draw[deliver, blue]           (R20) to[bend right=26] (P20);  
    \end{tikzpicture}%
    }
    \caption{Mapping to a 3$\times$3 WSE mesh.}
    \label{fig:wse_mapping}
  \end{subfigure}

  \caption{From RTL netlist to parallel execution on the WSE.}
  \label{fig:netlist-dag}
\end{figure}
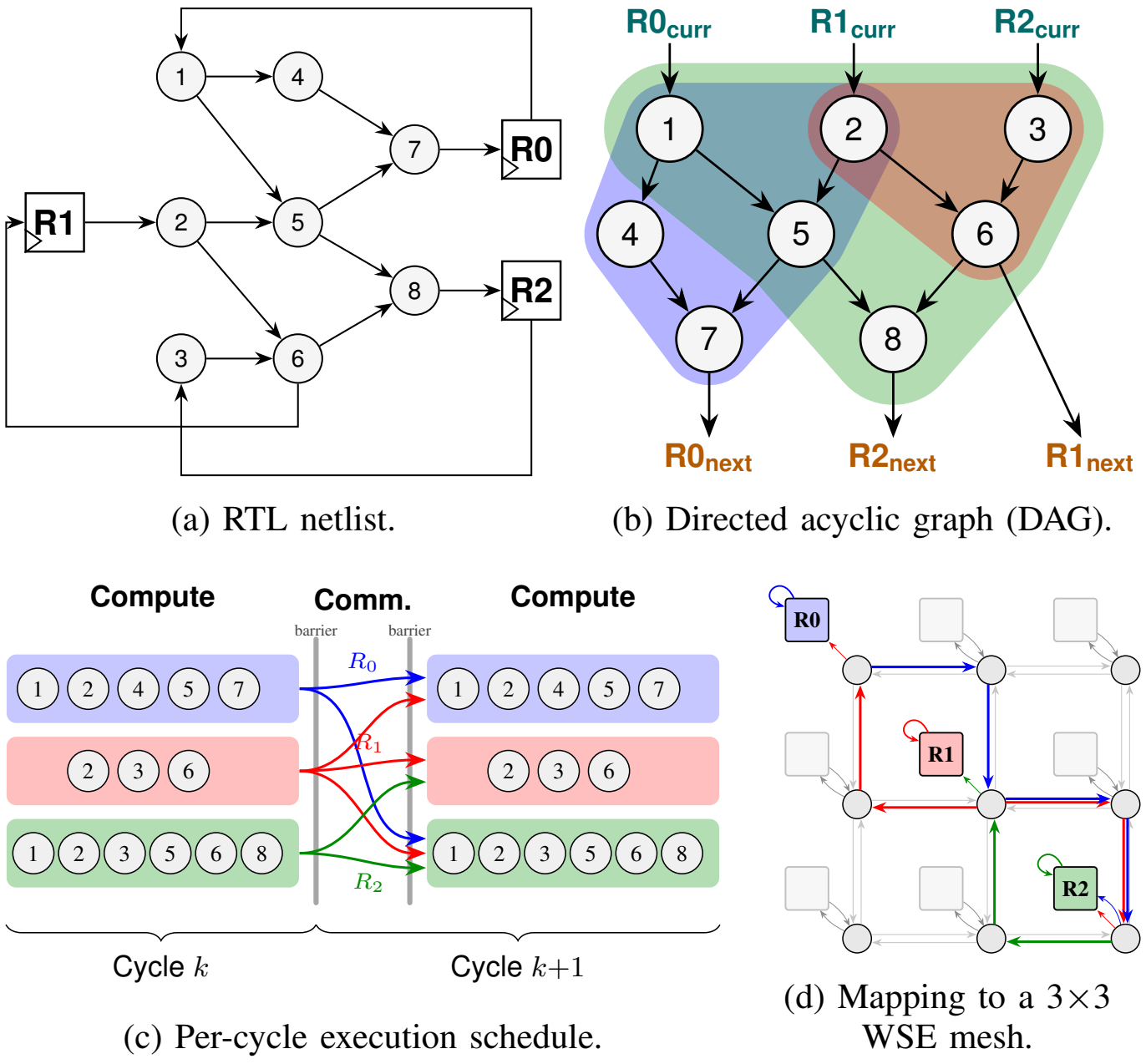

In an RTL design, sequential elements (registers and memories) hold state, while combinational logic between them computes each element's next value from the current state. All stateful elements update together on a clock edge. In this work we focus on single clock designs but WaferSim can be extended to designs with multiple clocks by having each PE update its state only when the current simulation clock edge corresponds to the edge controlling the state elements it is simulating.

\Cref{fig:netlist} shows a small netlist with three registers, R0--R2, connected through eight combinational nodes. For a cycle-accurate simulator it suffices to model each combinational node as zero-delay, since only the values sampled at the clock edge matter. Under this assumption the netlist reduces to the directed acyclic graph (DAG) of \Cref{fig:dag}: the current state values (\textcolor{dagread}{$R_{i,\text{curr}}$}) feed a sequence of combinational operations that produce the next state values (\textcolor{dagwrite}{$R_{i,\text{next}}$}).

A simulator can evaluate this DAG in one of two ways. An \emph{event-driven} simulator tracks which registers changed on the previous edge and re-evaluates only the downstream nodes reachable from them, pruning the rest of the DAG~\cite{ulrich1969exclusive,lewis1991hierarchical,beamer2020essent}. A \emph{full-cycle} simulator instead re-evaluates every node every cycle even if its inputs are unchanged, as Verilator does~\cite{snyder2018verilator}.

The DAG in \Cref{fig:dag} also exposes fine-grained parallelism: the next state computation of each register is an independent partition of the graph, so the three next state values can be computed concurrently. \Cref{fig:dag} colors the DAG into three such partitions, one per register, shown in blue, red, and green. Because nodes 1, 2, and 5 each feed more than one register's next state, partitioning the DAG for parallel execution forces this shared combinational work to be duplicated across the workers that need it~\cite{wang2023repcut}.

\Cref{fig:schedule} gives the resulting per-cycle schedule: a \emph{communication} phase, in which every worker sends its newly computed register values to the workers that need them, followed by a \emph{compute} phase, in which each partition evaluates its next state in parallel. In its simplest form, barriers separate the phases so that no worker reads a stale or half updated value, and the latency of one clock cycle is set by the longest message route plus the slowest partition's compute. This is a static bulk-synchronous parallel (BSP) schedule~\cite{valiant1990bridging}, as used by Manticore~\cite{emami2023manticore} and Parendi~\cite{emami2025parendi}. WaferSim needs only one barrier per cycle: each worker double-buffers its inputs, computing from one buffer while values for the next cycle land in the other, so the barrier between compute and the following communication phase (the left barrier in \Cref{fig:schedule}) is unnecessary. A worker sends its new state as soon as it is computed, overlapping communication with the compute still running on slower workers. The remaining barrier keeps every worker within a cycle of the others, so a fast worker's next values never overwrite ones a slower worker has not yet consumed. Because this schedule is fixed at compile time, every partition is evaluated on every cycle, making WaferSim a full-cycle simulator like Verilator.

\Cref{fig:wse_mapping} maps this schedule onto a 3$\times$3 tile of the WSE-2 mesh described in \Cref{sec:background-wse}: each register's partition is assigned to one PE, and register values move over the routing fabric rather than through shared memory. A partition that depends on its own newly computed value (true of all three registers here) reads that value locally within its own PE, so this \emph{loopback} dependency needs no fabric traffic and is drawn as a self loop on the PE rather than a route. Values needed by other partitions are carried as wavelets on distinct colors. As in \Cref{sec:background-wse}, different colors may share the same physical links; for example, the blue and red routes share hops in \Cref{fig:wse_mapping}.

\section{WaferSim Architecture}
\label{sec:architecture}

\begin{figure}[b]
  \centering
  \scalebox{0.85}{%
  \begin{tikzpicture}[
    font=\scriptsize\sffamily,
    >=Stealth,
    node distance=0.32cm and 0.28cm,
    block/.style={
      draw, rounded corners=2pt, align=center,
      minimum height=5.5mm, inner sep=3pt,
      fill=white, line width=0.5pt},
    io/.style={
      block, fill=gray!8, dashed},
    file/.style={
      block, fill=blue!6, font=\scriptsize\sffamily\itshape},
    tool/.style={
      block, fill=orange!10},
    region/.style={
      draw, dashed, rounded corners=3pt, inner sep=5pt, line width=0.7pt},
    lbl/.style={
      font=\tiny\sffamily\bfseries, anchor=north west},
    edata/.style={
      font=\scriptsize\sffamily\itshape, inner sep=1pt,
      fill=white, rounded corners=1pt},
    arr/.style={->, line width=0.45pt},
  ]

  \node[tool] (slang) {Slang};
  \node[io, right=0.5cm of slang] (hdl) {SystemVerilog};

  \node[block, below=0.44cm of slang] (moore) {Moore};
  \node[block, below=of moore, text width=2.4cm] (core) {Core Dialects\\[-2pt]
    {\fontsize{5}{6}\selectfont Seq \textbar{} Comb \textbar{} HW}};
  \node[block, below=of core] (arcilator) {Arcilator};

  \begin{scope}[on background layer]
    \node[region, fit=(moore) (core) (arcilator),
      fill=green!4, label={[lbl]north west:CIRCT~\cite{eldridge2021mlir}}] (circt) {};
  \end{scope}
  \node[file, anchor=west] (simexec) at ($(circt.east |- arcilator.east)+(0.28,0)$)
    {Simulation\\Executable};

  \node[block, below=1.25cm of arcilator] (netgen) {Netlist\\Generator};
  \node[block, right=1.85cm of netgen] (packer) {Packer};
  \node[block, below=of packer] (placer) {Placer};
  \node[block, below=of placer] (router) {Router};

  \node[block, below=0.55cm of netgen, xshift=-0.78cm] (kerngen) {Kernel\\Generator};
  \node[block, below=0.55cm of netgen, xshift=0.78cm] (layoutgen) {Layout\\Generator};

  \coordinate (backendpad) at ($(netgen.north)+(0,0.34)$);
  \coordinate (vprpad) at ($(packer.north)+(0,0.18)$);

  \begin{scope}[on background layer]
    \node[region, fit=(backendpad) (netgen) (kerngen) (layoutgen),
      fill=yellow!6, label={[lbl,align=left]north west:WaferSim\\Backend}] (backend) {};
    \node[region, fit=(vprpad) (packer) (placer) (router),
      fill=purple!5, label={[lbl]north west:VPR~\cite{elgammal2025vtr}}] (vpr) {};
  \end{scope}

  \coordinate (gencenter) at ($(kerngen)!0.5!(layoutgen)$);
  \node[tool, below=0.72cm of gencenter] (cslc) {cslc};
  \node[io, below=of cslc, text width=2.4cm] (wse) {WSE-2 Executable};

  \draw[arr] (hdl.west) -- (slang.east);
  \draw[arr] (slang) -- (moore);
  \draw[arr] (moore) -- (core);
  \draw[arr] (core) -- (arcilator);
  \draw[arr] (arcilator.east) -- (simexec.west);

  \draw[arr] (arcilator) -- node[edata, pos=0.28, right] {Arc IR} (netgen);

  \coordinate (netsplit) at ($(netgen.south) + (0,-0.22)$);
  \draw (netgen.south) -- (netsplit);
  \node[edata] at ($(netsplit)+(0,-0.1)$) {Netlist};
  \draw[arr] (netsplit) -| (kerngen.north);
  \draw[arr] (netsplit) -| (layoutgen.north);
  \draw[arr] (netgen.east) -- node[edata, pos=0.18, above] {.eblif} (packer.west);

  \draw[arr] (packer) -- (placer);
  \draw[arr] (placer) -- (router);

  \coordinate (placestub) at ($(placer.west)+(-0.78,0)$);
  \coordinate (routestub) at ($(router.west)+(-0.78,0)$);
  \draw (placer.west) -- (placestub);
  \draw[arr] (placestub) |- ([yshift=0.11cm]layoutgen.east);
  \node[edata, anchor=south west] at ($(placestub)+(-3pt,0pt)$) {.place};
  \draw (router.west) -- (routestub);
  \draw[arr] (routestub) |- ([yshift=-0.11cm]layoutgen.east);
  \node[edata, anchor=north west] at ($(routestub)+(-3pt,0pt)$) {.route};

  \coordinate (kernstub) at ($(kerngen.south)+(0,-0.2)$);
  \coordinate (layoutstub) at ($(layoutgen.south)+(0,-0.2)$);
  \draw (kerngen.south) -- (kernstub);
  \draw[arr] (kernstub) |- (cslc.west);
  \coordinate (kernbend) at (kernstub |- cslc.west);
  \node[edata, anchor=south east] at ($(kernbend)+(-2pt,2pt)$) {kernel.csl};
  \draw (layoutgen.south) -- (layoutstub);
  \draw[arr] (layoutstub) |- (cslc.east);
  \coordinate (layoutbend) at (layoutstub |- cslc.east);
  \node[edata, anchor=south west] at ($(layoutbend)+(0.5pt,-3.5pt)$) {layout.csl};

  \draw[arr] (cslc) -- (wse);

  \end{tikzpicture}}
  \caption{WaferSim compilation flow from RTL through CIRCT and VPR to CSL executables on WSE-2.
    The \emph{WaferSim Backend} is our toolchain that bridges Arc IR to CSL code.}
  \label{fig:flow}
\end{figure}
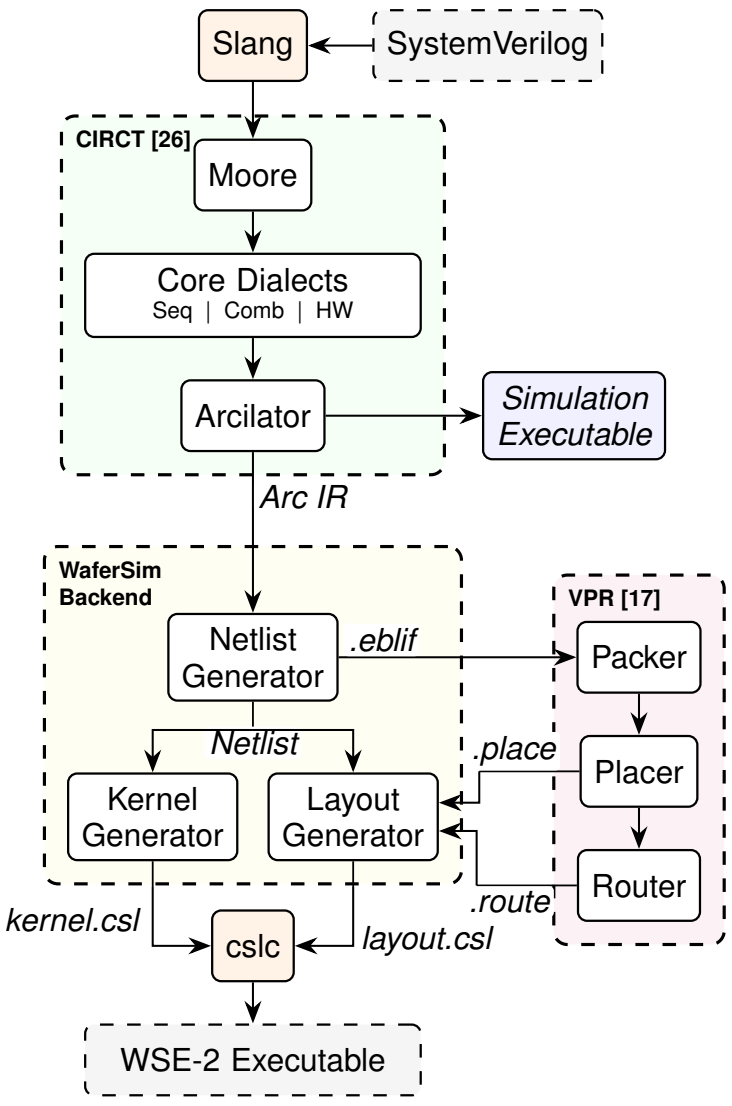

\Cref{fig:flow} shows how WaferSim compiles a SystemVerilog design into a program running on the WSE-2. A CIRCT-based~\cite{eldridge2021mlir} frontend (green) lowers the RTL to Arc IR. The \emph{WaferSim Backend} (yellow) turns that IR into a netlist and drives \emph{VPR}~\cite{elgammal2025vtr}, an open-source FPGA placement and routing flow (purple), to place its cells, each a partition of the design's dataflow graph (\Cref{fig:dag}), and route its nets. The backend then emits CSL, the WSE-2 programming language, which \texttt{cslc} compiles into a WSE-2 executable.

The flow mixes two styles of compilation: \emph{within} a PE it behaves like a software compiler, lowering combinational logic to instructions for the PE's processor, while \emph{between} PEs it behaves like an FPGA CAD flow, placing each cell on the wafer and routing the data dependencies among them as multicast nets. Because wafer mapping is framed as an FPGA placement and routing problem, an essentially unmodified VPR replaces the bespoke spatial compiler this would otherwise require.

\begin{table*}
  \caption{Benchmark designs and results: design size and simulation frequency. Speedups are WSE and FPGA frequency over single-thread Verilator.}
  \label{tab:benchmarks}
  \label{tab:throughput}
  \centering
  \footnotesize
  \setlength{\tabcolsep}{3pt}
  \begin{tabular}{l rrrrr rrrrr}
    \toprule
    & \multicolumn{5}{c}{Design size} & \multicolumn{5}{c}{Simulation frequency} \\
    \cmidrule(lr){2-6} \cmidrule(lr){7-11}
    Design & State elem. & LUTs & FFs & BRAM & DSPs & Verilator (kHz) & WSE (kHz) & WSE speedup & FPGA (MHz) & FPGA speedup \\
    \midrule
    fft-2048   & 1,494 & 18,409  & 26,882  & 12 & 0     & 470.0 & 1839.1 & 3.91$\times$ & 249.5 & 531$\times$ \\
    bitcoin    & 268   & 42,309  & 44,989  & 0  & 0     & 521.9 & 1454.3 & 2.79$\times$ & 108.0 & 207$\times$ \\
    conv2d     & 4,571 & 6,673   & 11,463  & 7  & 128   & 291.3 &  975.1 & 3.35$\times$ & 283.8 & 974$\times$ \\
    montecarlo & 7,385 & 167,157 & 126,982 & 0  & 1,440 &  29.3 &  542.9 & 18.53$\times$ & 112.1 & 3{,}826$\times$ \\
    \bottomrule
  \end{tabular}
\end{table*}

\subsection{Frontend: RTL to Arc IR}
\label{sec:arch-frontend}

WaferSim adopts CIRCT~\cite{eldridge2021mlir} as its frontend. Slang parses and elaborates the SystemVerilog source into CIRCT's \emph{Moore} dialect, which is lowered to the \texttt{hw}, \texttt{comb}, and \texttt{seq} dialects and then, by Arcilator~\cite{erhart2023arcilator}, to the \emph{Arc} dialect. Arcilator normally continues lowering Arc IR to a simulation executable, whereas WaferSim consumes the Arc IR directly.

Arc IR is a convenient entry point because it already exposes the register boundary partitioning of \Cref{fig:dag}. It represents the design as a set of state elements, each a register or memory block, together with the combinational function that computes that element's next value. Each such state element is therefore one partition of that DAG and maps to one PE. WaferSim performs no partitioning of its own; the state boundaries Arcilator already exposes are the partition.

\subsection{Netlist Generation}
\label{sec:arch-netlist}

The \emph{Netlist Generator} builds a hypergraph from the Arc IR. Each state element becomes a \emph{cell}, the compute for one register's next value, and each register value becomes a \emph{net}, a hyperedge from the single cell that produces the value to every cell that consumes it. A net is precisely a data dependency that must be multicast over the fabric, that is, one of the colored routes of \Cref{fig:wse_mapping}. The generator also injects one synthetic \emph{coordinator} cell, not present in the RTL, that drives the design's top level inputs and observes its outputs so the host can inject stimulus and read back results. The coordinator is placed and routed like any other PE.

The key step is how this netlist is handed to VPR. WaferSim writes it in an extended form of the Berkeley Logic Interchange Format (BLIF)~\cite{singh1992sis}, the netlist format VPR ingests. The extended blif (eblif) file declares a single blackbox primitive, and each cell is an instance of this primitive, with its sink nets connected to its input pins and its source nets to its output pins. The RTL design thus becomes a sea of identical primitives wired together by nets, with no logic left to synthesize or technology map in the FPGA CAD flow. VPR's task reduces to exactly the wafer mapping problem: \emph{place} each cell on a grid location, and \emph{route} each net across the fabric. This reformulation is what lets an FPGA placement and routing tool solve a wafer-scale mapping problem with minimal changes.

Registers are not the only stateful elements: memory blocks also hold state. Because a memory block can be large, transmitting its entire contents over the fabric every cycle would be prohibitively expensive and would make the communication phase the performance bottleneck. WaferSim therefore sends only the write data and write address on a memory block's net each cycle, letting consumers update their local copy while keeping fabric traffic independent of memory depth.

\subsection{Modeling the WSE-2 Fabric in VPR}
\label{sec:arch-vpr}

For VPR to produce a valid WSE-2 mapping, its FPGA architecture model must match the WSE-2 fabric described in \Cref{sec:background-wse}. WaferSim supplies a custom architecture, expressed in VPR's architecture description format~\cite{luu2011architecture}, with two ingredients.

First, the architecture uses a single tile type, and each tile hosts one primitive. A tile exposes $N_c$ input pins and $N_c$ output pins, where $N_c$ is the number of available colors on the fabric. A local full crossbar connects the primitive's pins to these tile pins, leaving the router free to assign each net any color. Each tile output pin then drives, and each input pin receives from, the set of routing tracks belonging to its own color. Routing a net on a given color's tracks is therefore equivalent to assigning it that color, so VPR chooses colors as a side effect of routing.

Second, WaferSim modifies VPR's routing resource graph so that its connectivity matches the fabric. Tracks of different colors are never connected to one another, so a net keeps its color from source to sink, with no color change mid-path. At each switch block, we add a single per-color constraint: all incoming wires of a given color, together with that color's output pin from the tile/PE, feed a single multiplexer that drives all outgoing wires of that color and the input pin. This gives each color a single entry point at the switch block, as required by the WSE-2 routing rules, which forbid a color from being accepted from more than one direction at once.

With this architecture model in place, VPR runs its standard flow. It packs (currently one primitive per tile), places by simulated annealing to minimize wirelength~\cite{mahmoudi2023respect}, and routes every net through the routing resource graph~\cite{murray2020air}, choosing a color and a sequence of routers/turns for each net. From VPR's output, the backend learns, for every register value, which PE computes it, where that PE sits, and the color and routing path from each PE output to its consumers.

\subsection{Code Generation}
\label{sec:arch-codegen}

Two generators turn the placed and routed netlist into CSL. The \emph{Kernel Generator} emits one kernel per PE with two parts. The first is the compute: it lowers the tile's combinational cone (the \texttt{comb} and \texttt{hw} operations of its body, such as arithmetic, comparison, and multiplexing) into CSL code that runs on the PE's processor. The second part is fabric plumbing: a wavelet-triggered receive task per incoming net, a transmit task that sends each produced value on its assigned color, and the per-cycle BSP schedule.

The \emph{Layout Generator} emits the single top level program that assembles the wafer. It places each PE kernel at its $(x,y)$ location, fills unused tiles with a filler PE, and configures the fabric's routes and colors from VPR's output. Finally, \texttt{cslc} compiles the layout and kernels into the WSE-2 executable.

\section{Experimental Evaluation}
\label{sec:evaluation}

\subsection{Experimental Setup}
\label{sec:eval-setup}

\noindent\textbf{Benchmarks.}
We evaluate WaferSim on four designs spanning a range of application domains and sizes: \texttt{bitcoin}, an open-source Bitcoin miner~\cite{fpgaminer}; \texttt{montecarlo}, a Monte Carlo engine for stock-option pricing~\cite{tian2008design}; \texttt{conv2d}, a single convolutional layer generated by the HPIPE CNN accelerator~\cite{hall2020hpipe}; and \texttt{fft-2048}, a pipelined 2048-point streaming FFT~\cite{dblclockfft}. Design size is currently bounded not by the number of PEs but by per-PE memory: each state element, together with its PE's code, must fit in 48~KB of local SRAM, so designs with large memory blocks cannot yet pass through our flow. \Cref{tab:benchmarks} reports each design's size in state elements, which WaferSim maps onto PEs, alongside post-synthesis resource counts from Vivado as a familiar reference point.

\begin{figure}[t]
  \centering
  \begin{subfigure}[b]{0.49\columnwidth}
    \centering
    \includegraphics[width=\linewidth]{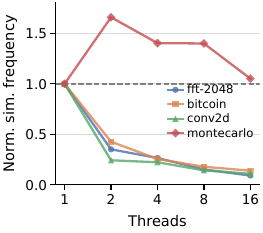}
    \caption{Verilator thread scaling}
    \label{fig:verilator-scaling}
  \end{subfigure}
  \hfill
  \begin{subfigure}[b]{0.49\columnwidth}
    \centering
    \includegraphics[width=\linewidth]{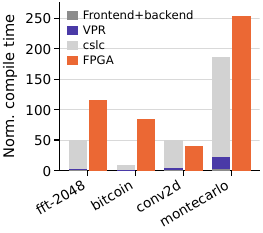}
    \caption{Compile time}
    \label{fig:compile-time}
  \end{subfigure}
  \\[4pt]
  \begin{subfigure}[b]{\columnwidth}
    \centering
    \includegraphics[width=\linewidth]{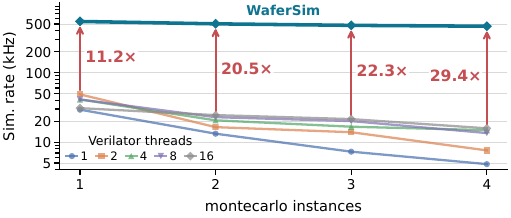}
    \caption{Scalability}
    \label{fig:scalability}
  \end{subfigure}
  \caption{(\subref{fig:verilator-scaling})~Verilator frequency versus thread count, relative to single-thread. (\subref{fig:compile-time})~WaferSim and FPGA compile time, relative to Verilator, with VPR and the FPGA flow highlighted. (\subref{fig:scalability})~Simulation rate as the \texttt{montecarlo} design is replicated one to four times.}
  \label{fig:eval}
\end{figure}

\noindent\textbf{Baselines and platforms.}
All experiments run on an Intel Xeon Gold 6146 CPU at 3.20\,GHz. Our CPU baseline is Verilator~\cite{snyder2018verilator} version 5.020. We also compare against FPGA-based emulation, which bounds simulation frequency but pays for it in long CAD compile times and limited design capacity per device. We synthesize, place, and route each design with Vivado 2025.2 targeting a Xilinx Virtex UltraScale+ FPGA, taking its post-route \(F_{\max}\) as the emulation frequency (\Cref{tab:throughput}) and its CAD runtime as the compile time (\Cref{fig:compile-time}).

\noindent\textbf{Metrics and methodology.}
WaferSim targets the Cerebras WSE-2 via the Cerebras SDK~\cite{selig2022cerebras} version 2.10.0. As we did not have access to WSE-2 hardware, all WSE results are collected from the SDK's cycle-accurate fabric simulator. Because PE tasks cannot be preempted and routing is static, WSE programs execute deterministically and are closely modeled by this simulator~\cite{luczynski2024near}. Its performance results have been shown to closely match measurements on WSE hardware~\cite{belli2026stencil}. We report performance as \emph{simulation frequency}, the number of simulated RTL clock cycles executed per second.

\subsection{Simulation Performance}
\label{sec:eval-perf}

\Cref{tab:throughput} compares per-benchmark simulation frequency on the CPU (Verilator), the FPGA, and the WSE. WaferSim outperforms single-thread Verilator on every benchmark, from 2.79$\times$ on \texttt{bitcoin} to 18.53$\times$ on the largest, \texttt{montecarlo}. FPGA emulation is orders of magnitude faster still, so WaferSim sits between the two approaches it hybridizes.

Verilator parallelizes a simulation with fine-grained shared memory threading: each thread evaluates one combinational node of \Cref{fig:dag} and synchronizes point-to-point with the threads producing its inputs~\cite{snyder2018verilator,sarkar1986compile}. Unlike WaferSim's register-level partitioning (\Cref{fig:schedule}), this node level scheme avoids duplicating combinational logic but synchronizes frequently~\cite{emami2025parendi}, and such fine-grained nodes offer little work to amortize that cost or fill the resulting stalls. As \Cref{fig:verilator-scaling} shows, frequency therefore peaks at one or two threads, then declines~\cite{wang2023repcut,emami2025parendi}: only \texttt{montecarlo} gains from multi-threading, while smaller designs are synchronization bound. This motivates spreading the work across many simple PEs with cheap communication.

\subsection{Scalability}
\label{sec:eval-scalability}

To study how each simulator scales with design size, we replicate our largest benchmark, \texttt{montecarlo}, two to four times and measure the simulation rate of WaferSim and of Verilator across thread counts (\Cref{fig:scalability}). Both simulators slow down as the design grows, but Verilator degrades faster: from one copy to four, WaferSim's simulation frequency drops by only 15\%, from 542.9\,kHz to 463.5\,kHz, while the fastest Verilator configuration drops by 68\%, from 48.6\,kHz to 15.8\,kHz. Larger designs expose more independent work, so more Verilator threads become worthwhile: the fastest configuration shifts from two threads on a single copy to sixteen on four. Even so, comparing WaferSim against the fastest Verilator at each size, the speedup grows from 11.2$\times$ to 29.4$\times$, as WaferSim's spatial parallelism scales better than Verilator's multi-threading.

\subsection{Compile Time}
\label{sec:eval-compile}

\Cref{fig:compile-time} compares compile time across the WaferSim and FPGA flows, normalized to each benchmark's Verilator compile time. It breaks WaferSim's compile time into the frontend/backend, VPR flow, and \texttt{cslc} stages of \Cref{sec:architecture}. All compile times are measured with 16 threads, except VPR, which runs on a single thread. End to end, WaferSim lands between the two approaches it hybridizes: slower to compile than Verilator, whose compile time covers both translating the RTL to C++ and compiling and linking the generated code, and faster than the FPGA CAD flow on every benchmark except \texttt{conv2d}. WaferSim's compile time is dominated by \texttt{cslc}, which accounts for 88--96\% of it and on \texttt{conv2d} alone exceeds the FPGA flow's runtime. Compiling each PE's kernel is independent of every other PE, making the \texttt{cslc} stage an ideal target for parallel compilation, yet it scales poorly with thread count. Optimizing \texttt{cslc} lies outside the scope of this paper, though we expect its runtime could be reduced substantially.

The highlighted bars in \Cref{fig:compile-time} show VPR and the FPGA CAD flow. Both map a netlist onto a spatial architecture through placement and routing, yet their runtimes differ drastically: VPR is 11.5$\times$ to 276$\times$ faster (11.9$\times$ on \texttt{montecarlo}, our largest design), even though it runs on one thread while Vivado uses 16. Two differences explain this gap. First, VPR operates on an abstract netlist of state elements, far smaller than the primitive-level (LUT and FF) netlist of the FPGA flow: on \texttt{montecarlo}, 7{,}385 primitives (one per state element) versus 294{,}139, a 40$\times$ smaller problem. Second, VPR targets a simple device model of the WSE-2 (\Cref{sec:arch-vpr}), a single tile type per PE with a small, regular routing resource graph, whereas Vivado must model a complex FPGA architecture with heterogeneous tiles and a far larger, more intricate routing resource graph. Together, a smaller netlist and a simpler device make WaferSim's placement and routing problem far easier to solve than the one the FPGA CAD flow faces.

\subsection{Per-PE Compute Utilization}
\label{sec:eval-utilization}

\begin{figure}[t]
  \centering
  \begin{subfigure}[b]{0.49\columnwidth}
    \centering
    \includegraphics[width=0.82\linewidth]{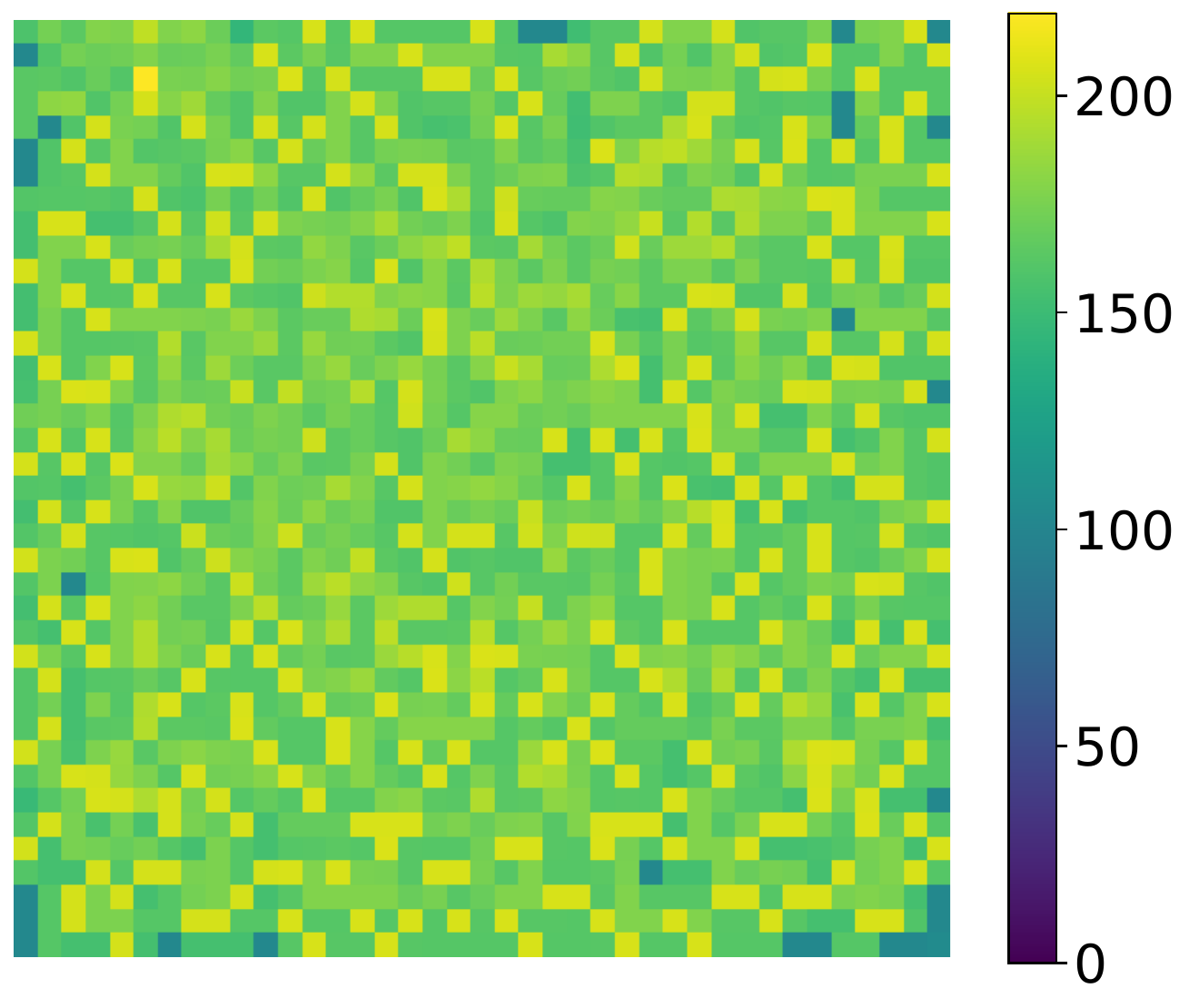}
    \caption{\texttt{fft-2048} (balanced).}
    \label{fig:compute-fft}
  \end{subfigure}
  \hfill
  \begin{subfigure}[b]{0.49\columnwidth}
    \centering
    \includegraphics[width=0.82\linewidth]{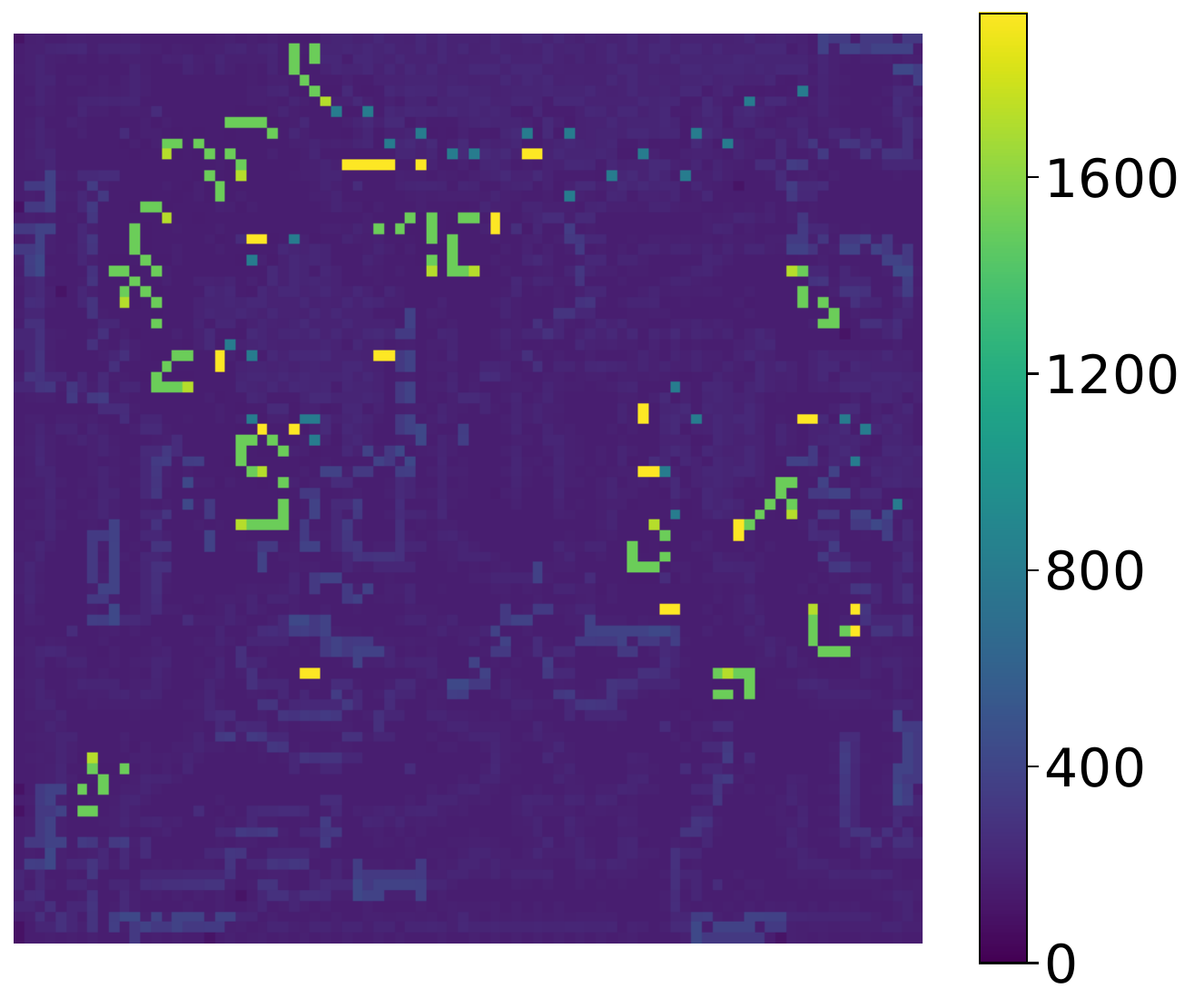}
    \caption{\texttt{montecarlo} (imbalanced).}
    \label{fig:compute-mc}
  \end{subfigure}
  \caption{Per-PE compute time by wafer location (brighter is more compute); color scales are independent per panel.}
  \label{fig:compute-util}
\end{figure}

Assigning one state element to each PE makes a PE's per-cycle work equal to the size of its combinational cone, which varies from one state element to the next: in \Cref{fig:dag}, the partition that computes $R_{2,\text{next}}$ evaluates six combinational nodes, whereas the one for $R_{1,\text{next}}$ evaluates only three.

How unevenly this work spreads across the wafer is highly design dependent, as \Cref{fig:compute-util} shows by mapping each PE's average compute time onto its location. On \texttt{fft-2048} (\Cref{fig:compute-fft}) compute is nearly uniform: as a heavily pipelined design with a regular dataflow graph, its work spreads evenly across PEs, so the busiest PE does only 1.3$\times$ the median PE's work and all PEs reach the barrier together. On \texttt{montecarlo} (\Cref{fig:compute-mc}), by contrast, the spread is severe: a handful of hotspot PEs compute for up to 1900 wafer cycles (per simulation clock cycle) while the median PE finishes in 170. The bulk-synchronous barrier holds every PE before the next compute phase until the slowest one finishes and its values arrive. The lightly loaded majority therefore idles for most of each cycle, waiting on these few hotspots, so compute utilization is low.

Packing several low-compute state elements, chosen by their inter-element connectivity, into a PE would even out the load and shrink the idle gap. Co-locating partitions with overlapping cones also avoids the logic that register-level partitioning duplicates across PEs. Fewer occupied PEs also shrink the VPR placement and routing problem and lower the per-cycle synchronization cost. The grouping must stay balanced, though, so that a packed PE does not itself become a new compute hotspot that stalls the barrier.

\section{Related Work}
\label{sec:related}

\noindent\textbf{Manycore and spatial accelerators.}
Closest to WaferSim is work that scales simulation across many simple cores joined by direct communication. Manticore~\cite{emami2023manticore} is a custom manycore, prototyped on an FPGA with 225 cores, that applies the static bulk-synchronous schedule WaferSim also uses. RAMP~\cite{feng2026ramp} takes this further with 1296 custom cores tailored for RTL simulation, linked by a hierarchical network-on-chip. Parendi~\cite{emami2025parendi} is the first to push RTL simulation to a few thousand cores, spreading it across up to 5888 cores on four Graphcore IPUs, where off-chip communication between the IPUs becomes the bottleneck. WaferSim carries this trend onto a single wafer, keeping every core and its traffic on-chip. WaferSim is also the first to cast RTL simulation as a spatial mapping problem: prior manycore simulators partition the design to assign work to cores, but have no placement and routing stages.

\noindent\textbf{FPGA emulation.}
FPGA-based emulation reaches the highest simulation throughput of any approach. It underlies the commercial emulators Cadence Palladium~\cite{cadence_palladium}, Synopsys ZeBu~\cite{synopsys_zebu}, and Siemens Veloce~\cite{siemens_veloce}, which scale to billions of gates but remain proprietary and costly, and open platforms that span single-FPGA simulation to multi-FPGA clusters~\cite{wawrzynek2007ramp,karandikar2018firesim,whangbo2024fireaxe}. Its recurring cost is compilation, and a design too large for one FPGA must be partitioned, with inter-FPGA signals time-multiplexed over scarce I/O pins~\cite{hung2018challenges}. WaferSim borrows emulation's spatial execution but avoids its long compile times (\Cref{sec:eval-compile}) and needs no partitioning.

\noindent\textbf{Other platforms.}
Software simulators run on CPUs: Verilator compiles RTL to multithreaded C++~\cite{snyder2018verilator}, and techniques such as replication-aided partitioning~\cite{wang2023repcut}, circuit deduplication~\cite{wang2024don}, and tensor algebra formulations~\cite{zhu2026rteaal} cut the synchronization cost that bounds fine-grained parallelism on shared memory. GPU-based simulators~\cite{zhang2024gl0am,guo2025gem} provide massive data parallelism, but their SIMT execution model is a poor fit for RTL's fine-grained, bit-level logic and irregular dataflow graph.

\section{Conclusion and Future Work}
\label{sec:conclusion}

RTL simulation's parallelism is fine-grained, and conventional hardware loses it to synchronization and communication overhead. WaferSim instead maps cycle-accurate RTL simulation onto the many lightweight cores and cheap interconnect of the Cerebras WSE-2. By framing wafer mapping as an FPGA placement and routing problem, it reuses VPR rather than a custom spatial compiler, achieving up to 18.5$\times$ speedup over Verilator. WaferSim thereby opens a new point between cheap but slow CPU simulation and fast but expensive FPGA emulation.

In future work, we plan to pack several low-compute state elements onto each PE, reducing both idle time and PE count, and to lift the per-PE memory limit by splitting large memory blocks across multiple PEs.

\bibliographystyle{IEEEtran}
\bibliography{references}

\end{document}